\RequirePackage{xr-hyper}
\documentclass[pdflatex,sn-mathphys-num]{sn-jnl}
\usepackage{graphicx}%
\usepackage{amsmath,amssymb,amsfonts}%

\usepackage{mathtools}%
\usepackage{mathrsfs}%
\usepackage[title]{appendix}%
\usepackage{xcolor}%
\usepackage{textcomp}%
\usepackage{booktabs}%
\usepackage{longtable}%
\usepackage{array}%
\usepackage{enumitem}%
\usepackage{tikz}%
\usepackage{pgfplots}%
\pgfplotsset{compat=1.17}%
\let\orcidlogo\relax
\usepackage{orcidlink}%
\usetikzlibrary{arrows.meta,calc,positioning}%
\usepackage[nameinlink,capitalise]{cleveref}%

\newcommand{\Z}{\mathbb{Z}}

\newcommand{\one}{\mathbf{1}}
\newcommand{\FP}{\mathrm{FP}}
\newcommand{\eps}{\varepsilon}

\newcommand{\abs}[1]{\lvert #1\rvert}

\makeatletter
\patchcmd{\@maketitle}{Corresponding author(s). E-mail(s): \corrauthemail}{Corresponding author: Elshad Allahyarov, e-mail: \href{mailto:elshad.allakhyarov@case.edu}{elshad.allakhyarov@case.edu}}{}{\PackageWarning{patch}{corresponding-author patch failed}}
\makeatother
\newcommand{\modb}[1]{#1}

\newcommand{\ylw}[1]{}

\definecolor{issred}{RGB}{215,0,0}\definecolor{fixgreen}{RGB}{0,128,40}
\newcounter{rflagc}

\definecolor{auditred}{RGB}{215,0,0}
\definecolor{auditgreen}{RGB}{0,128,40}
\definecolor{auditblue}{RGB}{0,60,220}
\definecolor{audityellow}{RGB}{214,168,0}

\definecolor{sigreen}{RGB}{0,140,60}
\newcommand{\SIkeep}[1]{#1}
\newcommand{\SIon}{\begingroup\color{sigreen}\let\modb\SIkeep}

\newcommand{\SIfloat}{\color{sigreen}\let\modb\SIkeep}
\makeatletter
\newcommand{\xralias}[2]{\expandafter\let\csname r@#1\expandafter\endcsname\csname r@#2\endcsname\expandafter\let\csname r@#1@cref\expandafter\endcsname\csname r@#2@cref\endcsname}
\makeatother
\newcommand{\uiss}[2]{}
\newcommand{\ufix}[1]{}
\newcommand{\udel}[1]{}
\newcommand{\keepdel}[1]{}

\newcommand{\colourlegend}{}
\newcommand{\rissue}[2]{}
\newcommand{\gfix}[1]{}

\AtBeginDocument{}
\AtBeginDocument{\let\origeqref\eqref\renewcommand{\eqref}[1]{Eq.~\origeqref{#1}}}
\begin{document}

\title[Second-order flatness selects the Regge weight on the Kuhn lattice]{\texorpdfstring{Second-order flatness selects the Regge weight on the Kuhn lattice}{Second-order flatness selects the Regge weight on the Kuhn lattice}}

\author[1]{\fnm{Jonathan} \sur{Washburn}\,\orcidlinkc{0009-0001-8868-7497}}

\author*[1,2,3,4]{\fnm{Elshad} \sur{Allahyarov}\,\orcidlinkc{0000-0001-7212-4713}}\email{elshad.allakhyarov@case.edu}

\affil[1]{\orgname{Recognition Physics Institute}, \orgaddress{\city{Austin}, \state{Texas} \postcode{78701}, \country{USA}}}

\affil[2]{\orgdiv{Department of Physics}, \orgname{Case Western Reserve University}, \orgaddress{\city{Cleveland}, \state{Ohio}, \country{USA}}}

\affil[3]{\orgdiv{Institut f\"ur Theoretische Physik II: Weiche Materie}, \orgname{Heinrich-Heine-Universit\"at D\"usseldorf}, \orgaddress{\street{Universit\"atsstra{\ss}e~1}, \postcode{40225} \city{D\"usseldorf}, \country{Germany}}}

\affil[4]{\orgdiv{Theoretical Department}, \orgname{Joint Institute for High Temperatures, Russian Academy of Sciences (IVTAN)}, \orgaddress{\street{13/19 Izhorskaya Street}, \city{Moscow} \postcode{125412}, \country{Russia}}}

\abstract{\modb{In Regge calculus the curvature is concentrated on triangles, and Regge's action multiplies the deficit angle of each triangle by its area. Other functions of the area, called weights, also give actions that vanish on flat lattices. Here we require that the flat lattice remains a solution for any placement of its vertices in Minkowski space. In the continuum, this follows from the covariance of the vacuum field equations. We impose it on the Kuhn triangulation of the hypercubic lattice. The backgrounds are the Lorentzian lattices left free by the field equations, and the Euclidean lattice. The requirement is expanded order by order in the vertex displacement. Stationarity and gauge invariance of the quadratic action do not fix the weight. At each background they leave one further quadratic action besides Regge's, whose waves travel at a shifted speed. This speed follows from the long-wavelength formula of the companion paper, recomputed exactly. At second order, the displacement of a single vertex already removes this action. Thus, up to normalization, the value, slope and curvature of the weight at the flat areas are fixed, and gauge invariance of the quadratic action follows. The proof is reduced to one $11\times11$ minor whose numerator has coefficients of one sign. Therefore, a twice differentiable weight that keeps every flat configuration a solution is a multiple of the area. The same is true for the linear term in the deficit angles of actions with higher powers of them, and for a weight used on every triangulation.}}

\maketitle
\colourlegend

\section{Introduction}\label{sec:intro}

\modb{In Regge calculus spacetime is built from flat blocks, and the field equations follow from the condition that Regge's action is stationary \cite{Regge1961}. In this action each triangle contributes its area multiplied by its deficit angle. The deficit angle measures the curvature concentrated on the triangle. We call the function of the area that multiplies the deficit angle the weight. An action with any other weight also vanishes whenever all deficit angles vanish. This is the case on every flat configuration of the blocks. Actions other than Regge's are in use. Effective spin foams use the area Regge action \cite{Dittrich2024}. In this action the areas of the triangles are the variables. Actions with higher powers of the deficit angles, such as the curvature-squared terms of Ref.~\cite{HamberWilliams1984}, contain a term linear in the deficit angles. This term again carries a weight. Therefore, the question arises which condition selects Regge's weight on a given lattice.}

\modb{Two criteria are known. First, for Regge's weight the action approaches the Einstein--Hilbert action when the edge lengths of the simplices tend to zero \cite{CheegerMullerSchrader1984}. Second, a weight can be tested by a symmetry. The equations of general relativity keep their form under any change of coordinates \cite{Einstein1916AdP,MTW1973}. For a flat configuration of blocks the counterpart is a displacement of the corners of the blocks \cite{RocekWilliams1981,DittrichFreidelSpeziale2007,BahrDittrich2009a}. Such a displacement changes the edge lengths and leaves the configuration flat. We call the term of the action of second order in the changes of the edge lengths the quadratic action. For Regge's weight and for some other weights the quadratic action is unchanged by such displacements. This property is called gauge invariance. Improved actions are constructed so that this symmetry holds also on curved configurations \cite{BahrDittrich2009b,DittrichKaminskiSteinhaus2014}. These actions lie outside the class studied here (\cref{sec:discussion}).}

\modb{Gravitational waves are the wave solutions of the equations for small changes of the edge lengths. In the companion paper \cite{PaperI}, below called Paper I, we derived the dispersion relation of these waves for Regge's action on a flat lattice. The dispersion relation gives the frequency of the waves for each wavelength and direction, and hence their speed. Paper I calls these waves the graviton. Paper I also describes Regge calculus, the Lorentzian interval and the place of Regge's action in simplicial quantum gravity. Here we use the same setting.}

\modb{However, neither criterion fixes the weight on a given lattice. The limit of vanishing edge lengths constrains the weight only for areas that tend to zero. Gauge invariance does not determine the weight either. A modified action can be gauge invariant and still give the gravitational waves a speed different from that of Regge's action (\cref{sec:hinge}). Thus, a criterion is missing that selects the weight at finite edge lengths.}

\modb{In this paper we suggest such a criterion, taken from general relativity. In the absence of matter the Minkowski metric solves Einstein's equations in every coordinate system. Therefore, every flat metric is a solution \cite{MTW1973,Wald1984}. This property is a consequence of the covariance of the field equations under diffeomorphisms. In Regge calculus its counterpart is the requirement that the flat lattice remains a solution for every placement of its vertices in Minkowski space. We call this requirement the flatness principle. A placement displaces the corners of the blocks and keeps every deficit angle zero. A placement linear in the position is a uniform strain. Such a strain changes the flat metric in the same way everywhere. Every flat configuration of the lattice arises from a placement (\cref{sec:conditions}). We impose the requirement order by order in the amplitude of the displacement or strain (\cref{sec:conditions}). The condition of second order is new.}

\modb{The aim of this paper is to determine which weights satisfy the flatness principle on the lattice of Paper I. A lattice is an arrangement of the blocks that is unchanged by a set of translations. The vertices of our lattice have four integer coordinates. The Kuhn triangulation cuts each four-dimensional unit cube into twenty-four simplices \cite{Freudenthal1942,Kuhn1960}. The edge lengths are those of a flat spacetime with the metric $g_\kappa$ of \cref{sec:setting}. The time axis of this metric is the main diagonal $\one$ of the cube. The restriction to $\kappa>\tfrac12$ keeps all flat dihedral angles real. We call these flat lattices the backgrounds. We obtain the following results (\cref{sec:hingeresults}).}

\begin{enumerate}[label=(\roman*),leftmargin=*]
\item \modb{The first two orders do not determine the weight. These orders are the stationarity of the flat lattice and the gauge invariance of the quadratic action. At a given background they leave one further quadratic action besides Regge's. We call the weight that produces this action the second weight. In \cref{sec:hinge} we derive the speed of the waves of this action from the long-wavelength formula of Paper I. We recompute this formula exactly from the lattice (\cref{sec:setting}).}
\item \modb{At each background with $\kappa>\tfrac12$, and at the Euclidean value $\kappa=0$, the condition of second order leaves only Regge's weight. This holds up to the normalization of the weight and up to terms of third order in the deviations of the areas from their flat values. The displacement of a single vertex at orders zero and two is sufficient. Gauge invariance of the quadratic action then follows from this displacement.}
\item \modb{A weight that is twice differentiable and keeps every flat configuration of the lattice a solution equals a multiple of the area for every positive area (SI \cref{SI-si:fixed}). The same holds for a weight used on every triangulation. It holds also for the term linear in the deficit angles of an action that contains higher powers of them. As a result, the action is fixed on curved configurations as well. A weight tuned to one background is fixed through second order at the four flat areas of that background.}
\end{enumerate}

\modb{All three results are obtained for the Kuhn lattice, each within the limits stated with it. The second and the third results do not use the long-wavelength formula of Paper I.}

\modb{The rest of the paper is organized as follows. In \Cref{sec:setting} we give the backgrounds $g_\kappa$, the hinge action and the long-wavelength formula of Paper~I. We recompute this formula here.}
\modb{In \Cref{sec:hinge} we require that the displaced or uniformly strained flat lattice remains a solution at orders zero, one and two in the amplitude. We then determine which area-dependent weights satisfy this requirement.}
\modb{In \Cref{sec:discussion} we discuss the meaning of the selection and its relation to the graviton of Paper~I. We also state what the selection leaves open and the restrictions under which the results hold.}
\modb{\Cref{sec:conclusions} summarizes the result.}
\modb{Sections, equations, figures and tables numbered with the prefix S are in the supplementary information (SI). The notation is listed in SI \cref{SI-app:nomenclature}.}

\section[Backgrounds and the hinge action]{Backgrounds and the hinge action}\label{sec:setting}

The lattice, its symmetry and the Bloch Hessian of a hinge action are derived in Paper I \cite{PaperI}. In this section we collect the objects used below. The vertices are the points of $\Z^4$. Each unit cell is cut into the $24$ simplices of the Kuhn triangulation \cite{Freudenthal1942,Kuhn1960}. An edge joins $x$ to $x+d$ with $d\in\{0,1\}^4\setminus\{0\}$. We denote by $n_d=\sum_ad_a$ the number of unit steps of the edge. We denote the coordinate steps as $e_a$, and $\one=(1,1,1,1)$. The symmetry group of the triangulation and the Bloch Hessian $K(k)$ are those of Paper I.

The flat backgrounds assign the squared lengths
\begin{equation}\label{eq:flat}
\ell^\kappa(d)=d^{\top}g_\kappa d=n_d(1-\kappa n_d),\qquad g_\kappa=I-\kappa\one\one^{\top},\qquad \one=(1,1,1,1).
\end{equation}
For $\kappa>\tfrac14$ the metric $g_\kappa$ is Lorentzian, and its time axis is along $\one$. For $\kappa>\tfrac12$ every flat triangle is timelike. All lengths below are given in units of the lattice spacing. The wave covector and the lattice rest frame are defined as in Paper I.

We exclude the backgrounds $\tfrac14<\kappa\le\tfrac12$. For $\tfrac14<\kappa<\tfrac12$ a triangle of class A is spacelike, and at $\kappa=\tfrac12$ it is null. The classes of triangles are defined below. For such a triangle the dihedral angle is not the real angle of a timelike hinge \cite{Sorkin1975}. The discriminant of that angle is $(2\kappa-1)/(4\kappa-1)$ (SI \cref{SI-eq:deltatau}). The factor $2\kappa-1$ is also a denominator of the system solved here (SI \cref{SI-app:code}). Thus, $\kappa=\tfrac12$ is a pole of the calculation. The second weight was obtained from the derivatives at timelike hinges. An imaginary continuation of $\sqrt{2\kappa-1}$ does not define the action of a null or spacelike hinge. No symmetry of the lattice relates two values $\kappa>\tfrac12$. Therefore, $\kappa$ is a modulus of the flat lattice \cite{PaperI}.

The hinges are the triangles. For a function $\varphi$ of the area we consider the action
\begin{equation}\label{eq:hingeaction}
S_\varphi=\sum_{\tau}\varphi(A_{\tau})\,\delta_{\tau},\qquad \delta_{\tau}=2\pi-\sum_{\sigma\ni \tau}\theta_{\tau,\sigma},
\end{equation}
where $\theta_{\tau,\sigma}$ is the dihedral angle of the simplex $\sigma$ at the triangle $\tau$. Regge's weight is $\varphi(A)=A$ \cite{Regge1961}. A triangle with the vertices $x$, $x+a$, $x+a+b$ has the type $(n_a,n_b,n_{a+b})$. The lattice symmetry distinguishes four classes of triangles. Class A has the type $(1,1,2)$, class B the types $(1,2,3)$ and $(2,1,3)$, class C the types $(1,3,4)$ and $(3,1,4)$, and class D the type $(2,2,4)$. For $\kappa>\tfrac12$ the flat squared areas of classes A, B, C and D are $\tfrac14(2\kappa-1)$, $\tfrac12(3\kappa-1)$, $\tfrac34(4\kappa-1)$ and $4\kappa-1$.

In Paper I the Bloch Hessian of Regge's action is reduced at long wavelength to the linearized Einstein--Hilbert action of the background. We denote by $Q_2$ the quadratic form of a constant strain $h$ and a wave covector $k$. It is the term of second order in $k$ that remains after the elimination of the non-metric edge variations. This form reads
\begin{equation}\label{eq:leading}
Q_2(h;k)=-\tfrac14\sqrt{4\kappa-1}\;\FP_{g_\kappa}(h;k),
\end{equation}
which holds for every $\kappa>\tfrac12$. For $0\le\kappa<\tfrac14$ it holds with $\sqrt{4\kappa-1}$ replaced by $\sqrt{\abs{\det g_\kappa}}$ \cite{PaperI,RocekWilliams1981}. Here $\FP_{g_\kappa}$ is the Fierz--Pauli form of $g_\kappa$ \cite{FierzPauli1939}. On a transverse-traceless polarization this form describes the lattice graviton of Paper I. This graviton propagates on the light cone of $g_\kappa$. We have recomputed \cref{eq:leading} for $\kappa>\tfrac12$ exactly from the Bloch Hessian of the lattice. The result holds identically in $\kappa$, in the ten components of $h$ and in the four components of $k$ (SI \cref{SI-si:leadingexact}). The Bloch Hessian is even in $k$. At $k=0$ it annihilates the constant strains. Its block on the five non-metric edge variables of a vertex is invertible at $k=0$ for $\kappa>\tfrac12$. Therefore, the elimination of these variables changes the quadratic form only at fourth order in $k$. The shifted light cone of \cref{sec:hinge} is derived in this paper from this computation and from \cref{eq:Xredef}.

\section{Selection of the hinge weight}\label{sec:hinge}

\modb{The dispersion relation of Paper I \cite{PaperI} is obtained for the action with Regge's weight $\varphi(A)=A$.}  Other functions of the area give different quadratic actions. In this section we impose three conditions on the flat lattice and solve them for the area-dependent weights. \modb{The conditions are required for displacements of every wavelength, at orders zero, one and two in the amplitude of the displacement or strain.} 

\subsection{Three conditions}\label{sec:conditions}

\modb{In this subsection we formulate the conditions that a weight must satisfy. In \Cref{sec:hingeresults} we solve them.} We ask which weights $\varphi$ \modb{satisfy a requirement on flat configurations. The flat lattice, and every flat configuration obtained from it by a displacement of the vertices or by a constant strain, must be a solution of the lattice equations}. \modb{We expand this requirement in powers of the amplitude $\eps$ of the displacement or strain}. This expansion gives the three conditions below. \modb{The conditions contain a hinge weight only through} its Taylor expansion to second order about the four flat areas.\modb{ We consider lattice-symmetric weights that are twice differentiable at the four flat areas. Such a weight is one function of the area for each of the four hinge classes.} \modb{The twelve coefficients $p_{0c}$, $p_{1c}$, $p_{2c}$ of this expansion fix the value, slope and curvature of the weight at the four flat areas. We call them the jet values of the weight \cite{Saunders1989}. They are defined by}
\begin{equation}\label{eq:jets}
\varphi_c(A)=a_cp_{0c}+p_{1c}(A-a_c)+\frac{p_{2c}}{2a_c}(A-a_c)^2+O\bigl((A-a_c)^3\bigr),\qquad c\in\{\mathrm A,\mathrm B,\mathrm C,\mathrm D\}.
\end{equation}
On every flat configuration all deficit angles vanish, and therefore $S_\varphi=0$. The gradient of $S_\varphi$\modb{ is its derivative with respect to the edge variables $\ell$. At a solution the gradient vanishes. On a flat configuration it is given by} \cite{Regge1961}
\begin{equation}\label{eq:gradient}
\mathcal E=-\sum_\sigma\sum_{\tau\subset\sigma}\varphi(A_{\tau})\,\frac{\partial\theta_{\tau,\sigma}}{\partial\ell} .
\end{equation}
\modb{Two families of configurations are flat for every value of their parameter $\eps$. The first family consists of the displaced lattices
\begin{equation}\label{eq:displaced}
\ell_{\eps}(x,d)=(d+\eps\Delta\xi)^{\top}g_\kappa(d+\eps\Delta\xi),\qquad \Delta\xi=\xi(x+d)-\xi(x),
\end{equation}
for any vertex displacement field $\xi$. The second family consists of the strained lattices
\begin{equation}\label{eq:strained}
\ell_{\eps}(d)=d^{\top}(g_\kappa+\eps{}h)d
\end{equation}
for any constant symmetric $h$.} These families contain every flat configuration of the lattice. The edge lengths of a flat configuration are induced by an embedding of the vertices in Minkowski space. If $g_\kappa$ is held fixed, every embedding is a displacement of the vertices. If the vertices are held at the lattice points, every other constant metric is a constant strain of $g_\kappa$. The two paths differ at second order in $\eps$. A displacement that reproduces a strain at first order changes the squared edge lengths by a term of order $\eps^2$. In contrast, the strain path is linear in $\eps$. The flatness principle states that every flat configuration of the lattice is a solution. In general relativity the pull-back of a solution by a diffeomorphism is again a solution, and every flat metric is the pull-back of the Minkowski metric \cite{Wald1984}. The flatness principle is the lattice form of this covariance at a flat solution. Regge's action satisfies it exactly (\cref{eq:reggegradient}). Along the two families we impose the Taylor coefficients of the principle,
\begin{equation}\label{eq:conditions}
\text{(O0)}\ \ \mathcal E\big|_{\eps=0}=0,\qquad \text{(O1)}\ \ \frac{d\mathcal E}{d\eps}\Big|_{\eps=0}=0,\qquad \text{(O2)}\ \ \frac{d^2\mathcal E}{d\eps^2}\Big|_{\eps=0}=0 .
\end{equation}
Condition (O0) is the stationarity of the flat lattice. Condition (O1) states that the displacement fields of every wave covector and the constant strains are zero modes of the quadratic action. For the displacements this is exact gauge invariance of the quadratic action\modb{. This invariance under displacements of the vertices corresponds to the invariance of general relativity under changes of coordinates \cite{RocekWilliams1981,BahrDittrich2009a}}. Condition (O2) states that the displaced and strained flat geometries \modb{remain stationary at second order in $\eps$. This is the lattice counterpart} of the property of general relativity that every flat metric solves the field equations\modb{ \cite{MTW1973}}. Thus, conditions (O0)--(O2) are consequences of the flatness principle. At a single background they involve the weight only through its jet at the four flat areas. Since $\mathcal E$ is linear in $\varphi$, each condition is a linear system for the twelve jet values. Regge's weight satisfies all three conditions on every flat family, \modb{because by Schl\"afli's identity the gradient $\mathcal E$ of the action of Regge's weight is
\begin{equation}\label{eq:reggegradient}
\mathcal E=\sum_{\tau}\bigl(\partial A_{\tau}/\partial\ell\bigr)\,\delta_{\tau},
\end{equation}
which vanishes on every flat configuration \cite{Regge1961,Schlafli1858,SuarezPeiro2000}.} We solve the linear systems exactly for all $\kappa>\tfrac12$ at once (SI \cref{SI-si:hingeproof,SI-app:code}). The four flat areas are distinct. Therefore, every set of jet values is realized by a single function $\varphi(A)$ common to all classes. Hence, at a given background the classification below \modb{holds equally for weights that are one function of the area for all four classes.} Such a function may differ between backgrounds. \modb{An action that is defined without reference to a background}\modb{ has one weight $\varphi$ for all backgrounds. The backgrounds} $g_\kappa$ are themselves flat configurations of the lattice. This case is treated at the end of \cref{sec:hingeresults}.

\subsection[Solutions of the three conditions]{\modb{Solutions of the three conditions}}\label{sec:hingeresults}

\modb{In the subsubsections below we give the solutions one condition at a time, from (O0) alone to all three conditions together. The last two subsubsections treat fixed weights and actions nonlinear in the deficit angles. A fixed weight is given by one function of the area on all backgrounds.} 

\begin{table}[t]
\caption{Free jet values of an area-dependent hinge weight (\cref{eq:jets}) under the conditions \eqref{eq:conditions} at a single background, for every $\kappa>\tfrac12$ and for $\kappa=0$. \modb{The numbers of free values and the solutions are proved for all $\kappa>\tfrac12$ by exact computation} with $\kappa$ as a variable, and exactly at $\kappa=0$ (\cref{sec:hingeresults})\modb{. The vectors $p_0$, $p_1$, $p_2$ collect the jet values of the four classes, and $\bar\one=(1,1,1,1)$. The vector $w$ is given in \cref{eq:w}, and $\alpha$, $\beta$, $\gamma$ are free numbers}}\label{tab:jets}
\centering\small
\begin{tabular}{@{}lcl@{}}
\toprule
conditions & free values & solutions\\
\midrule
none & 12 & $p_{0c},p_{1c},p_{2c}$ arbitrary\\
(O0) & 10 & $p_0\in\operatorname{span}\{\bar\one,w\}$\\
(O0), (O1) & 7 & $p_0=\alpha\bar\one+\gamma w$, $p_1=\beta\bar\one-\gamma w$, $p_2$ arbitrary\\
(O0), (O1), (O2) & 1 & $p_0=p_1=\alpha\bar\one$, $p_2=0$ (Regge, up to normalization)\\
\botrule
\end{tabular}
\end{table}

\subsubsection[Stationarity and quadratic gauge invariance]{\modb{Stationarity and quadratic gauge invariance}} \Cref{tab:jets} summarizes the solutions. For every $\kappa>\tfrac12$ and at $\kappa=0$, stationarity restricts the values $p_{0c}$ to the span of $\bar\one=(1,1,1,1)$ and
\begin{equation}\label{eq:w}
w(\kappa)=\bigl(5-16\kappa,\ 1,\ 8\kappa-3,\ 8\kappa-3\bigr)
\end{equation}
in the order of the classes A, B, C, D. The weight $p_0=w(\kappa)$ satisfies (O0) identically in $\kappa$ (see SI \cref{SI-app:code}). \modb{Conditions (O0) and (O1) together restrict $p_0$ and $p_1$ to the family
\begin{equation}\label{eq:p0p1}
p_0=\alpha\bar\one+\gamma w,\qquad p_1=\beta\bar\one-\gamma w
\end{equation}
with three free numbers $\alpha$, $\beta$ and $\gamma$. These conditions do not restrict $p_2$.} The combination $p_0=2\bar\one$, $p_1=\bar\one$ has a vanishing quadratic action. This follows from the derivative of Schl\"afli's identity \cite{Schlafli1858,Regge1961,SuarezPeiro2000}. Therefore, the quadratic actions of the family are
\begin{equation}\label{eq:family}
S^{(2)}=(2\beta-\alpha)\,S^{(2)}_{\mathrm R}+\gamma\,S^{(2)}_X ,
\end{equation}
where $S^{(2)}_{\mathrm R}$ is the second variation of the Regge action and $S^{(2)}_X$ that of the weight with $p_0=w$, $p_1=-w$. An example of such a weight is $\varphi_c(A)=w_ca_c^2/A$\modb{ in a neighbourhood of the flat areas}. We call this weight $X$. Its jet values depend on $\kappa$\modb{. Therefore, a function with the jet values of $X$ is a different function of the area at each background}.\modb{ Hence, besides the normalization of Regge's action, the first two conditions leave one further number $\gamma$. In the next two subsubsections we derive its effect on gravitational waves.}

\subsubsection[Quadratic action of the weight \texorpdfstring{$X$}{X}]{\modb{Quadratic action of the weight $X$}} For every $\kappa>\tfrac12$ the second variation of the weight $X$ is exactly
\begin{equation}\label{eq:Xredef}
S^{(2)}_X=(1-f)\,S^{(2)}_{\mathrm R}+(2\kappa-1)\,f\,\partial_\kappa S^{(2)}_{\mathrm R},\qquad f=8(3\kappa-1)(4\kappa-1),
\end{equation}
where $\partial_\kappa S^{(2)}_{\mathrm R}$ is the derivative of the Regge second variation \modb{with respect to $\kappa$ at fixed edge fields}. \modb{\Cref{eq:Xredef} holds for the Bloch Hessians at every $k$} (see SI \cref{SI-app:code}). By \eqref{eq:flat},
\begin{equation}\label{eq:lengthshift}
\ell^\kappa+\eps\,n_d^2=\ell^{\kappa-\eps} .
\end{equation}
\modb{Hence, up to sign, $\partial_\kappa S^{(2)}_{\mathrm R}$ is the change} of the Regge second variation under the shift $\ell(d)\mapsto\ell(d)+\eps n_d^2$ of the flat squared lengths\modb{. This shift is the change} $\kappa\to\kappa-\eps$ of the background at fixed edge field $u$. Thus, for area-dependent weights, stationarity and exact quadratic gauge invariance leave, besides Regge's quadratic action, \modb{only its derivative with respect to $\kappa$ at fixed edge fields}.

\subsubsection[Effective metric and ghost-free range]{\modb{Effective metric and ghost-free range}} 
\begin{figure}[t]
\centering
\includegraphics[width=0.96\textwidth]{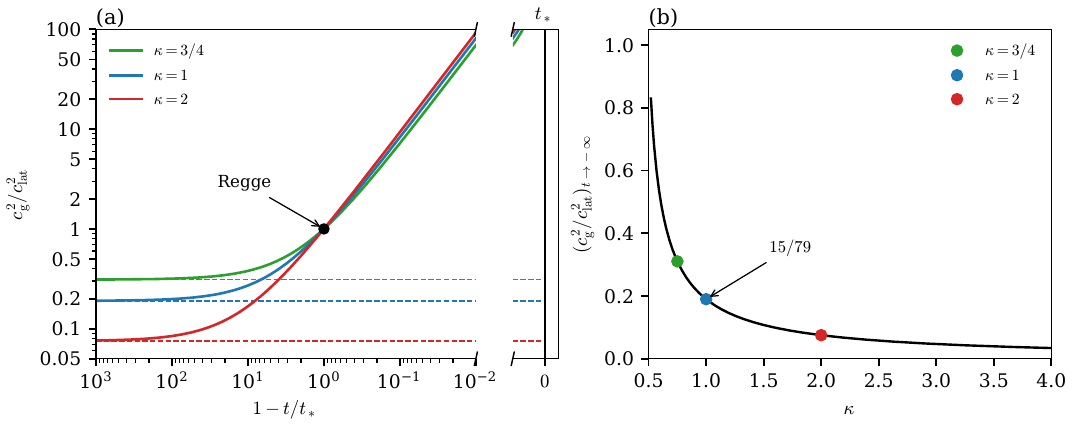}
\caption{(a) Speed ratio $c_{\mathrm g}^2/c_{\mathrm{lat}}^2=(4\kappa'-1)/(4\kappa-1)$ of the gauge-invariant actions $S^{(2)}_{\mathrm R}+tS^{(2)}_X$ for $t<t_*$ (\cref{eq:kappaprime,eq:speedratio}). The ratio is plotted against $1-t/t_*$ on logarithmic axes, so that $t$ grows to the right. After the axis break the horizontal scale is linear down to $1-t/t_*=0$. In this variable the ratio is $r+(1-r)/(1-t/t_*)$. Here $r$ is the limit \eqref{eq:ratiomin}. The curves are for $\kappa=\tfrac34$, $1$ and $2$, from top to bottom on the left. Dashed lines are the limits \eqref{eq:ratiomin}. They are approached as $t\to-\infty$ and are not attained. The dot marks Regge's weight, $t=0$. The vertical line is the ghost threshold $t=t_*$. There the ratio grows without bound. (b) The limit \eqref{eq:ratiomin} as a function of $\kappa>\tfrac12$. The three values of $\kappa$ of panel (a) are marked. At $\kappa=1$ the limit is $\tfrac{15}{79}$.}\label{fig:hinge}
\end{figure}

A shift of the background changes the metric on whose light cone the graviton propagates. \modb{Since \cref{eq:Xredef} holds for the Bloch Hessians at every $k$}, the long-wavelength form of $S^{(2)}_{\mathrm R}+tS^{(2)}_X$ follows from \eqref{eq:leading} and from the dependence of the Fierz--Pauli form on $\kappa$ (see SI \cref{SI-si:effmetric}). The exact result is
\begin{equation}\label{eq:kappaprime}
\begin{gathered}
Q_2\bigl[S_{\mathrm R}+tS_X\bigr]=\Bigl(1-\frac t{t_*}\Bigr)\sqrt{\frac{4\kappa'-1}{4\kappa-1}}\;Q_2\bigl[S_{\mathrm R}\bigr]_{\kappa\to\kappa'},\\
\kappa'=\kappa+\frac{8(2\kappa-1)(3\kappa-1)(4\kappa-1)\,t}{1-t/t_*},
\end{gathered}
\end{equation}
with
\begin{equation}\label{eq:tstar}
t_*=[8(3\kappa-1)(8\kappa-3)-1]^{-1}>0 .
\end{equation}
\modb{Therefore, at long wavelength the gravitational waves of the action $S_{\mathrm R}+tS_X$ propagate} on the light cone of $g_{\kappa'}$, and their speed ratio is
\begin{equation}\label{eq:speedratio}
c_{\mathrm g}^2/c_{\mathrm{lat}}^2=(4\kappa'-1)/(4\kappa-1),
\end{equation}
where $c_{\mathrm g}$ is the speed of gravitational waves and $c_{\mathrm{lat}}$ that of the light cone of $g_\kappa$. \modb{For the action of the edge lengths alone, without matter, \cref{eq:kappaprime} shows} that at long wavelength the quadratic action of $S_{\mathrm R}+tS_X$ \modb{is a multiple of the Regge quadratic action on the background $g_{\kappa'}$. The factor is positive for $t<t_*$}. The speed ratio compares the cone of the waves with the cone of the background edge lengths (\cref{eq:speedratio}). The kinetic term of the graviton\modb{ is the part of its action that contains the time derivatives. It} has the sign of Regge's kinetic term only for $t<t_*$. For $t>t_*$ the graviton is a ghost\modb{. A ghost is a wave whose energy is negative \cite{Sbisa2015}}. In the ghost-free range $\kappa'$ increases monotonically from its limit at $t\to-\infty$ to infinity at $t\to t_*$. Therefore, the speed ratio takes every value above the limit
\begin{equation}\label{eq:ratiomin}
\Bigl(\frac{c_{\mathrm g}^2}{c_{\mathrm{lat}}^2}\Bigr)_{t\to-\infty}=\frac{3(8\kappa-3)}{8(3\kappa-1)(8\kappa-3)-1},
\end{equation}
which is not attained. \modb{At $\kappa=1$ this limit is $\tfrac{15}{79}$.}\modb{\Cref{fig:hinge} shows the speed ratio for $\kappa=\tfrac34$, $1$ and $2$ together with the ghost threshold $t=t_*$. It also shows the lower limit as a function of $\kappa$.} \modb{The speed ratio grows without limit only as} $t\to t_*$. There the normalization $1-t/t_*$ of the kinetic term tends to zero.

\subsubsection[Selection at second order]{\modb{Selection at second order}} For every $\kappa>\tfrac12$ and at the Euclidean $\kappa=0$, the system (O0)--(O2) has a single solution up to normalization. This solution is $p_{0c}=p_{1c}=1$ and $p_{2c}=0$. We solve the system on two constant strains and on the displacement of one vertex. This displacement changes the edge lengths of the $120$ simplices that contain the vertex. Regge's weight satisfies the three conditions on every flat family. Every weight that satisfies them for every displacement and every constant strain satisfies them in particular on these fields. Therefore, if only Regge's weight solves the system on these fields, it is the only solution for all displacements and constant strains. For $\kappa>\tfrac12$ the system on these fields equals $\tfrac12\sqrt{4\kappa-1}$ times a matrix $N(\kappa)$ over the rational functions of $\kappa$. Each denominator that occurs is a product of powers of $2\kappa-1$, $3\kappa-1$ and $4\kappa-1$. One $11\times11$ minor of $N(\kappa)$ is a polynomial divided by $(4\kappa-1)^{11}$. Written in powers of $\kappa-\tfrac12$, the polynomial has only negative coefficients. Hence the minor has no zero for $\kappa\ge\tfrac12$ (SI \cref{SI-si:hingeproof}). As a result, the rank is $11$ at every $\kappa>\tfrac12$, and the single null direction is Regge's weight. For (O0) and (O1) the same matrix gives the counts in \cref{tab:jets}. A finite set of fields gives an upper bound on that solution space. The seven-dimensional family attains this bound for every displacement and every constant strain. The reason is that \cref{eq:Xredef} is an equality of trigonometric polynomials in the wave covector, identically in $\kappa$. A term of order $(A-a_c)^3$ does not enter the quadratic action. Thus, the graviton at the order kept here is fixed once the jet is fixed. The cubic term stays free at a single background. The details are given in SI \cref{SI-si:hingeproof,SI-app:code}.

The displacement of the single vertex already suffices, and condition (O1) is not needed as an input. On that field alone, conditions (O0) and (O2) have rank $11$ over $\mathbb Q(\kappa)$. Their null vector is Regge's weight. One $11\times11$ minor of these rows is $20825\,P(\kappa)/[944784\,(4\kappa-1)^7]$. Here $8P(\tfrac12+u)$ is a polynomial of degree seven in $u$ with positive integer coefficients (SI \cref{SI-eq:certificate}). The minor has no zero for $\kappa\ge\tfrac12$. The same rank holds in exact arithmetic at $\kappa=0$. Thus, gauge invariance of the quadratic action is a consequence of the flatness principle at orders zero and two along vertex displacements. The two constant strains alone leave three jet values free at every $\kappa>\tfrac12$ (SI \cref{SI-tab:subsystems}). \modb{Among the solutions of (O0) and (O1), condition (O2) excludes} $X$, the second-derivative jet values $p_{2c}\ne0$ and the combination $p_0=2\bar\one$, $p_1=\bar\one$. \modb{\Cref{tab:jets} shows that condition (O2) is independent of (O0) and (O1). It cannot be replaced} by the requirement that the cubic action vanishes on displacement and strain modes\modb{. The cubic action is the term of third order of the action}. Since $S_\varphi$ vanishes on every flat configuration, this cubic action vanishes for every weight that satisfies (O0) and (O1). Therefore, it does not distinguish the weights of the family \eqref{eq:family}.

\subsubsection[Fixed weights]{\modb{Fixed weights}} 
\begin{figure}[t]
\centering
\includegraphics[width=0.72\textwidth]{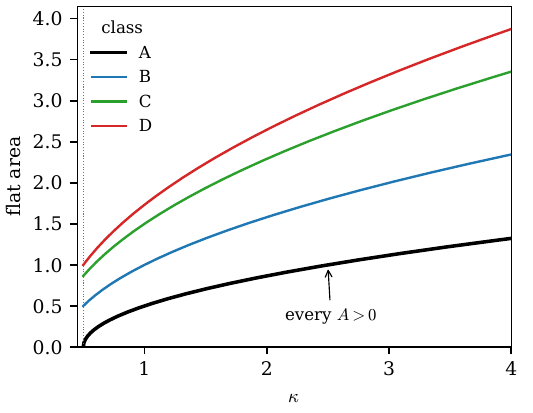}
\caption{Flat areas of the four hinge classes for $\kappa>\tfrac12$. The areas are the positive square roots of $\tfrac14(2\kappa-1)$, $\tfrac12(3\kappa-1)$, $\tfrac34(4\kappa-1)$ and $4\kappa-1$. Only the class A area approaches $0$ as $\kappa$ approaches $\tfrac12$. It also grows without bound, and therefore it takes every positive value. The fixed-weight result uses this fact.}\label{fig:classarea}
\end{figure}

The conditions above constrain the jet\modb{ of the weight at one background. The jet is the set of jet values}. Therefore, the weights they admit may depend on $\kappa$, as $X$ does. The flatness principle itself constrains the weight at every area that occurs on a flat configuration. Every background $g_{\kappa'}$ with $\kappa'>\tfrac12$ is a flat configuration of the lattice. It is reached from $g_\kappa$ by a placement of the vertices linear in the position. Hence, the principle implies (O0)--(O2) at every $\kappa'>\tfrac12$ for the same function $\varphi$. The squared area of class A is $\tfrac14(2\kappa-1)$. The area itself is the positive square root $\tfrac12\sqrt{2\kappa-1}$. It takes every positive value for $\kappa>\tfrac12$ (\cref{fig:classarea}). As a result, the jet \eqref{eq:jets} has vanishing second derivative at every positive area. The value and the slope are those of one multiple of the area. This gives the following statement, which is proved in SI \cref{SI-si:fixed}. \emph{A twice differentiable weight $\varphi$ on $(0,\infty)$ satisfies the flatness principle on the Kuhn lattice if and only if $\varphi(A)=\alpha A$ for every $A>0$}, with the normalization $\alpha$ free. For four functions $\varphi_c$, one for each class, the same holds with one $\alpha$ for all classes. In this case it holds on the range of the flat areas of each class. At one background, (O0)--(O2) fix the jet, also when the weight depends on the background. \modb{In addition, a member of the family $S_{\mathrm R}+tS_X$ with $t\ne0$ would shift the speed of gravitational waves relative to the cone of the background edge lengths (\cref{eq:speedratio}). This shift is of dimension four and of order $t$. A shift of dimension four has the same relative amount at all frequencies. } \modb{Condition (O2) adds a criterion for the action of the edge lengths alone, at a single background and without matter.}

Regge calculus uses one action on every triangulation. Consider a weight common to all triangulations that satisfies the flatness principle on each of them. It satisfies the principle on the Kuhn lattice, and therefore it equals $\alpha A$. Conversely, $\alpha A$ satisfies the principle on every triangulation, because Schl\"afli's identity holds simplex by simplex. Hence, for such a weight the selection holds on every lattice. The weight is then fixed at every positive area. As a result, the action is fixed on curved configurations as well, and there it is Regge's action.

\subsubsection[Actions nonlinear in the deficit angles]{\modb{Actions nonlinear in the deficit angles}} We consider the action $S=\sum_\tau F_\tau(\ell,\delta_\tau)$. Here $F_\tau$ is smooth, depends on the edge lengths near $\tau$, and satisfies $F_\tau(\ell,0)=0$. On a flat configuration all $\delta_\tau$ vanish. Therefore, every derivative of $F_\tau$ with respect to $\ell$ alone vanishes there, and we obtain
\begin{equation}\label{eq:Fgradient}
\frac{\partial S}{\partial\ell}=\sum_\tau\varphi_\tau\,\frac{\partial\delta_\tau}{\partial\ell},\qquad \varphi_\tau=\partial_\delta F_\tau(\ell,0).
\end{equation}
This is \cref{eq:gradient} with the weight $\varphi_\tau$. Therefore, the flatness principle and conditions (O0)--(O2) constrain only the term linear in the deficit angles. When this term depends on the area alone, the results above apply to it, and it is Regge's term. Terms of second and higher order in the deficit angles are left free. Among them are the curvature-squared terms of Ref.~\cite{HamberWilliams1984}. At a flat configuration they add to the second variation only $\tfrac12\sum_\tau\partial_\delta^2F_\tau\,(\delta^{(1)}_\tau)^2$. Here $\delta^{(1)}_\tau$ is the linearized deficit angle. This contribution vanishes on displacement and strain modes. For an edge field $d^\top hd\,e^{ik\cdot x}$ of covector $k$ it is of order $k^2$. This is because the terms of order $k^0$ and $k^1$ of that field are a constant strain and the edge field of a displacement quadratic in the position. Therefore, the additional terms change $Q_2$ only at fourth order in $k$, provided that the block of the non-metric edge variables at $k=0$ remains invertible. This holds for small coefficients of these terms (SI \cref{SI-si:deficit}). The graviton of \cref{eq:leading} is unchanged.

\section{Discussion}\label{sec:discussion}

\modb{In this section we discuss the meaning of the selection, its relation to the graviton of Paper I, and what it leaves open.}

\subsection[Meaning of the selection]{\modb{Meaning of the selection}} For every $\kappa>\tfrac12$ \modb{the selected weight gives gravitational waves that propagate at long wavelength on the light cone of the background metric}. Conditions (O0)--(O2)\modb{ in \cref{eq:conditions}} refer to flat geometries alone. Therefore, they hold for any parametrization of the edge lengths. The area variables of effective spin foams \modb{form a larger set of variables than the edge lengths} \cite{Dittrich2024,BorissovaDittrich2023}. \modb{For these variables neither the flat configurations nor the conditions (O0)--(O2) have been formulated yet}. Gauge invariance is condition (O1). It requires that a displacement of the vertices leaves the quadratic action unchanged. Together with (O0) it leaves the seven-dimensional family of \cref{tab:jets}. Conditions (O0)--(O2) are the first three Taylor coefficients of the flatness principle. The displacement of one vertex at orders zero and two already implies all of them. \modb{Therefore, the premise of the selection is the flatness principle. This principle is the lattice form of the covariance of the vacuum field equations at a flat solution. General relativity satisfies this covariance identically.}

\subsection[Relation to the graviton of Paper I]{\modb{Relation to the graviton of Paper I}} \modb{Paper I derives the dispersion relation of the graviton of Regge's action on the same backgrounds. The second weight found here would change that dispersion relation at long wavelength. Gravitational waves would then propagate on the light cone of $g_{\kappa'}$ (\cref{eq:kappaprime}). This cone differs from the light cone of the background. The shift is measured by comparing the cone of the waves with the cone of the background edge lengths (\cref{eq:speedratio}). We do not use as input the joint observation of GW170817 and GRB~170817A and the absence of gravitational Cherenkov radiation \cite{GW170817GRB,MooreNelson2001}. In this paper we do not evaluate $t$. Condition (O2) excludes the second weight without reference to matter.}

\subsection[Generic and specific features]{\modb{Generic and specific features}} \modb{The numbers found here are specific to the Kuhn lattice and to its backgrounds $g_\kappa$. These numbers are the vector $w$ of \cref{eq:w}, the threshold $t_*$ \modb{of \cref{eq:kappaprime}} and the limit \eqref{eq:ratiomin}. Regge's weight satisfies the three conditions on every triangulation, because Schl\"afli's identity holds simplex by simplex (\cref{sec:conditions}). A weight used on every triangulation is selected by the Kuhn lattice alone (\cref{sec:hingeresults}). Weights tuned to one background of another lattice may form other families at first order. }

\subsection[Limitations and open problems]{\modb{Limitations and open problems}} \modb{The analysis is classical.} We impose the flatness principle on flat configurations. There it fixes the weight at every positive area. Therefore, the action is Regge's on curved configurations as well. On curved configurations the vertex-displacement symmetry of Regge's action is broken \cite{DittrichFreidelSpeziale2007,BahrDittrich2009a}. This is a property of the selected action and is studied in those works. \modb{Coarse graining replaces the lattice by a coarser lattice that describes the same physics at larger scales \cite{DittrichKaminskiSteinhaus2014}. Whether quantization or coarse graining leads again to Regge's weight is not known.} The second-order selection at a single background is solved here for the Kuhn lattice. This selection also concerns weights tuned to that background. Actions whose term linear in the deficit angles depends on data other than the area lie outside the class studied here. The same holds for improved actions \cite{BahrDittrich2009b}. The area Regge action \cite{Dittrich2024,BorissovaDittrich2023} is compared with Regge's action in Paper I. The rank of the linear system is established by computer algebra. The proof reduces it to one $11\times11$ minor and to a sign pattern that can be read off. The matrix $N(\kappa)$ is supplied as plain text. Any computer algebra system can recompute the minor from it. \modb{The backgrounds $\tfrac14<\kappa\le\tfrac12$ are excluded. For these backgrounds a class A triangle is spacelike or null, and $\kappa=\tfrac12$ is a pole of the linear system. We state this where the backgrounds are defined.}

\section{Conclusions}\label{sec:conclusions}

\modb{We considered actions that weight each deficit angle by a function of the area of its triangle. We asked whether there is a condition that only one of these actions satisfies. On the Kuhn lattice with the flat Lorentzian backgrounds $g_\kappa$ the answer is as follows. The flatness principle requires that the flat lattice remains a solution for every placement of its vertices in Minkowski space. We find that at second order in the displacement only Regge's action satisfies this principle (\cref{sec:hingeresults}). This holds at each background with $\kappa>\tfrac12$ and at the Euclidean value $\kappa=0$. It holds to second order in the deviations of the areas from their flat values. The displacement of a single vertex is sufficient, and gauge invariance of the quadratic action follows. A twice differentiable weight that satisfies the principle equals $\alpha A$ for every $A>0$, with $\alpha$ free (SI \cref{SI-si:fixed}). The same holds for a weight used on every triangulation. It holds also for the term linear in the deficit angles of actions that contain higher powers of them. Therefore, the action is fixed on curved configurations as well. We recompute the long-wavelength formula of Paper I exactly. The shifted propagation speed of the further gauge-invariant action follows from this formula. However, the selection of the weight does not use it. The next steps are quantization, coarse graining, and the conditions for the area variables of effective spin foams.}

\backmatter

\bmhead{Supplementary information}
\modb{The supplementary information (SI) contains the notation, the hinge classes, the exact recomputation of the long-wavelength formula, the proofs of the selection of the hinge weight and the computational methods. Online Resource 1 (\texttt{ESM\_1.zip}) contains the Python code and its output (see SI \cref{SI-app:code}). The code reproduces every computer-assisted statement of the paper and of the SI.}

\section*{Statements and Declarations}

\paragraph{Funding} No funding was received for conducting this study.

\paragraph{Competing interests} \modb{The authors have no competing interests to declare that are relevant to the content of this article.}

\paragraph{Ethics approval and consent to participate} Not applicable.

\paragraph{Consent for publication} Not applicable.

\paragraph{Data availability} \modb{No external datasets were analysed. All numbers reported are derived in the text or computed by the code of Online Resource 1, described in SI \cref{SI-app:code}.}

\paragraph{Materials availability} Not applicable.

\paragraph{Code availability} The code is provided as Online Resource 1 with this submission. A README file lists each script, the statement of the article that it checks and its output.

\subsection*{Author Contributions}

\textbf{Jonathan Washburn:} Conceptualization, Methodology, Formal analysis, Software, Investigation, Writing -- original draft, Writing -- review \& editing.
\textbf{Elshad Allahyarov:} Investigation, Validation, Writing -- review \& editing, Project administration (journal correspondence).
Both authors reviewed and approved the final manuscript.


\end{document}


\title[Supplementary information]{\texorpdfstring{Supplementary information for ``Second-order flatness selects the Regge weight on the Kuhn lattice''}{Supplementary information for ``Second-order flatness selects the Regge weight on the Kuhn lattice''}}

\author[1]{\fnm{Jonathan} \sur{Washburn}\,\orcidlinkc{0009-0001-8868-7497}}

\author*[1,2,3,4]{\fnm{Elshad} \sur{Allahyarov}\,\orcidlinkc{0000-0001-7212-4713}}\email{elshad.allakhyarov@case.edu}

\affil[1]{\orgname{Recognition Physics Institute}, \orgaddress{\city{Austin}, \state{Texas} \postcode{78701}, \country{USA}}}

\affil[2]{\orgdiv{Department of Physics}, \orgname{Case Western Reserve University}, \orgaddress{\city{Cleveland}, \state{Ohio}, \country{USA}}}

\affil[3]{\orgdiv{Institut f\"ur Theoretische Physik II: Weiche Materie}, \orgname{Heinrich-Heine-Universit\"at D\"usseldorf}, \orgaddress{\street{Universit\"atsstra{\ss}e~1}, \postcode{40225} \city{D\"usseldorf}, \country{Germany}}}

\affil[4]{\orgdiv{Theoretical Department}, \orgname{Joint Institute for High Temperatures, Russian Academy of Sciences (IVTAN)}, \orgaddress{\street{13/19 Izhorskaya Street}, \city{Moscow} \postcode{125412}, \country{Russia}}}

\abstract{\modb{This supplementary information (SI) accompanies the article. Here we give the notation and the hinge classes. We recompute the long-wavelength formula exactly and prove the selection of the hinge weight. Finally, we describe the computational methods. Sections, equations, figures and tables numbered without the prefix S refer to the article.}}

\maketitle
\colourlegend

\renewcommand{\thesection}{S\arabic{section}}\renewcommand{\theequation}{S\arabic{equation}}\renewcommand{\thefigure}{S\arabic{figure}}\renewcommand{\thetable}{S\arabic{table}}
\setcounter{section}{0}\setcounter{equation}{0}\setcounter{figure}{0}\setcounter{table}{0}


 \section{Nomenclature}\label{app:nomenclature}

The table lists the symbols of the article and of this supplementary information, with the equation or section in which each is defined.

{\small
\renewcommand{\arraystretch}{1.15}
\begin{longtable}{@{}>{\raggedright\arraybackslash}p{0.2\textwidth}>{\raggedright\arraybackslash}p{0.58\textwidth}>{\raggedright\arraybackslash}p{0.14\textwidth}@{}}
\toprule
Symbol & Meaning & Where\\
\midrule
\endfirsthead
\toprule
Symbol & Meaning & Where\\
\midrule
\endhead
\bottomrule
\endfoot
$d$, $n_d$ & step of an edge, $d\in\{0,1\}^4\setminus\{0\}$; its number of unit steps & \cref{M-sec:setting}\\
$\one$, $e_a$ & $(1,1,1,1)$, time direction; coordinate unit vectors & \eqref{M-eq:flat}\\
$\kappa$, $g_\kappa$, $\ell^\kappa$ & background parameter; flat metric $I-\kappa\one\one^{\top}$; flat squared lengths & \eqref{M-eq:flat}\\
$k$ & wave covector & \eqref{M-eq:leading}\\
$\tau$, $\sigma$, $\theta_{\tau,\sigma}$ & hinge (triangle); four-simplex; dihedral angle & \eqref{M-eq:hingeaction}\\
$A_\tau$, $\delta_\tau$, $a_c$ & area; deficit angle; flat area of hinge class $c$ & \eqref{M-eq:hingeaction}\\
$\varphi$, $S_\varphi$, $S_{\mathrm R}$ & hinge weight; hinge action; Regge action & \eqref{M-eq:hingeaction}\\
A, B, C, D & hinge classes of types $(1,1,2)$; $(1,2,3),(2,1,3)$; $(1,3,4),(3,1,4)$; $(2,2,4)$ & \cref{M-sec:setting}\\
$p_{0c}$, $p_{1c}$, $p_{2c}$ & jet values $\varphi(a_c)/a_c$, $\varphi'(a_c)$, $a_c\varphi''(a_c)$ & \eqref{M-eq:jets}\\
$K(k)$ & Bloch Hessian of a hinge action, taken from Paper I & \cref{M-sec:setting}\\
$Q_2$ & long-wavelength quadratic form of a constant strain and a wave covector & \eqref{M-eq:leading}\\
$\FP_{g_\kappa}$ & Fierz--Pauli form of $g_\kappa$ & \eqref{M-eq:leading}\\
$\xi$, $h$ (constant), $\eps$ & displacement field; constant strain; family parameter & \eqref{M-eq:conditions}\\
$\mathcal E$ & gradient of $S_\varphi$ on flat configurations & \eqref{M-eq:gradient}\\
$w$ & \modb{second basis vector, besides $\bar\one$, of the solutions of (O0) for $p_0$}, in the order A--D & \eqref{M-eq:w}\\
$S^{(2)}_{\mathrm R}$, $S^{(2)}_X$ & \modb{second variations of the actions with Regge's weight and with the weight $X$} & \eqref{M-eq:family}\\
$X$ & the weight $p_0=w$, $p_1=-w$ & \eqref{M-eq:family}\\
$f$ & $8(3\kappa-1)(4\kappa-1)$ & \eqref{M-eq:Xredef}\\
$t$, $\kappa'$, $t_*$ & \modb{coefficient of $S^{(2)}_X$;} parameter of the effective metric; ghost threshold & \eqref{M-eq:kappaprime}\\
$\Phi_\kappa$ & $\sqrt{4\kappa-1}\,\FP_{g_\kappa}$ & \cref{si:effmetric}\\
$c_{\mathrm g}$, $c_{\mathrm{lat}}$ & speed of gravitational waves; speed of the light cone of $g_\kappa$ & \eqref{M-eq:kappaprime}\\
$\varpi$, $\Delta_\tau$, $N(\kappa)$ & $\sqrt{4\kappa-1}$; discriminant $M_{aa}M_{bb}-M_{ab}^2$ of the dihedral angle at $\tau$; \modb{the matrix of the system (O0)--(O2) divided by} $\tfrac12\varpi$ & Section~\ref{app:code}\\
$\bar\one$ & the vector $(1,1,1,1)$ over the four hinge classes & \eqref{M-eq:w}\\
$F_0$, $F_1$ & $(4\kappa-1)\FP_{g_\kappa}=F_0+\kappa F_1$ & \cref{si:effmetric}\\
$H_{ab\Delta}$, $K_0$, $K_2$ & coefficients of the Bloch Hessian; its terms of order $k^0$ and $k^2$ & \cref{si:leadingexact}\\
$V(h)$, $W$ & edge field $d^\top hd$ of a constant strain; the five non-metric edge variables & \cref{si:leadingexact}\\
$P(\kappa)$ & numerator of the certifying minor of the displacement rows & \eqref{eq:certificate}\\
$F_\tau$, $\varphi_\tau$, $\delta^{(1)}_\tau$ & action term nonlinear in $\delta_\tau$; its weight $\partial_\delta F_\tau(\ell,0)$; linearized deficit angle & \cref{si:deficit}\\
\end{longtable}}

\setcounter{table}{0}\renewcommand{\theHtable}{S\arabic{table}}
\section{Hinge classes at $\kappa=1$}\label{app:hinges}

 In this section we list the triangles of the lattice at $\kappa=1$ and their flat angles. The four classes are defined in \cref{M-sec:setting}. Up to translation there are $50$ triangles for every $\kappa$. Each of the $24$ simplices of a cell has ten triangles. This gives $240$ pairs of a simplex and one of its triangles. \modb{The $50$ triangles fall into the four symmetry classes A--D.} \Cref{tab:hinges} lists them at $\kappa=1$. At this value every coordinate step is null. \modb{At $\kappa=1$ the dihedral angles of the flat configuration are multiples of $\pi/6$. Around every hinge they add up to $2\pi$.}

\begin{table}[h]
\caption{Hinge classes of the flat Kuhn lattice at $\kappa=1$. A translation class is a triangle $x$, $x+a$, $x+a+b$ up to translation. Its type is $(n_a,n_b,n_{a+b})$. The letter denotes its symmetry class (\cref{M-sec:setting})}\label{tab:hinges}
\centering\small\setlength{\tabcolsep}{4pt}
\begin{tabular}{@{}lccccc@{}}
\toprule
type & class & translation classes & area & simplices per hinge & flat dihedral angles\\
\midrule
$(1,1,2)$ & A & 12 & $\tfrac12$ & 6 & $\tfrac{\pi}{6},\tfrac{\pi}{6},\tfrac{\pi}{6},\tfrac{\pi}{6},\tfrac{2\pi}{3},\tfrac{2\pi}{3}$\\
$(1,2,3)$, $(2,1,3)$ & B & $12+12$ & $1$ & 4 & $\tfrac{\pi}{2}\times4$\\
$(1,3,4)$, $(3,1,4)$ & C & $4+4$ & $\tfrac32$ & 6 & $\tfrac{\pi}{3}\times6$\\
$(2,2,4)$ & D & 6 & $\sqrt3$ & 4 & $\tfrac{\pi}{2}\times4$\\
\midrule
total & & 50 & & 240 pairs & \\
\botrule
\end{tabular}
\end{table}

\section{Hinge weights}\label{si:hinge}

\modb{In this section we give the derivations and proofs for the selection of the hinge weight in \cref{M-sec:hinge}.}

\subsection{Long-wavelength form recomputed}\label{si:leadingexact}
In this subsection we recompute \cref{M-eq:leading} for $\kappa>\tfrac12$ from the lattice. Per vertex, the second variation of a hinge action is $\tfrac12U^\dagger K(k)U$, with
\begin{equation}\label{eq:blochH}
K_{ab}(k)=\sum_\Delta H_{ab\Delta}\,e^{ik\cdot\Delta/2},
\end{equation}
where $a$ and $b$ run over the $15$ steps $d$. Here $\Delta$ is the difference of twice the midpoints of the two edges. We computed the coefficients $H_{ab\Delta}$ exactly with $\kappa$ kept as a symbol (\cref{app:code}). For Regge's weight and for the weight $X$ we find the following properties, identically in $\kappa$.
\begin{enumerate}[label=(\alph*),leftmargin=*]
\item $H_{ab\Delta}=H_{ab,-\Delta}$. Therefore, $K$ is even in $k$, and $K=K_0+K_2(k)+O(k^4)$ with $K_2(k)=-\tfrac18\sum_\Delta H_{ab\Delta}(k\cdot\Delta)^2$.
\item $K_0V(h)=0$ for every constant strain. Here $V(h)_d=d^\top hd$. The matrix $K_0$ is $\sqrt{4\kappa-1}$ times a rational matrix of rank $5$.
\item The unit vectors $W$ of the steps $(0,0,0,1)$, $(0,0,1,0)$, $(0,0,1,1)$, $(0,1,0,0)$ and $(1,0,0,0)$ complete the image of $V$ to a basis, and
\begin{equation}\label{eq:detW}
\det\bigl(W^\top K_0W\bigr)=\tfrac{3}{16}\,\kappa\,(2\kappa-1)^3\,(4\kappa-1)^{-3/2},
\end{equation}
which is nonzero for $\kappa>\tfrac12$.
\end{enumerate}
Elimination of the variables $W$ replaces $K$ on the strain fields by $V^\dagger KV-V^\dagger KW\,(W^\dagger KW)^{-1}W^\dagger KV$. By (a) and (b), $V^\dagger KW$ is of order $k^2$. Therefore, the correction is of order $k^4$, and $Q_2(h;k)=V(h)^\top K_2(k)V(h)$. For Regge's weight this form equals $-\tfrac14\sqrt{4\kappa-1}\,\FP_{g_\kappa}(h;k)$ identically in $\kappa$. The comparison covers all $550$ coefficients of the products of two components of $h$ and two components of $k$. Of these coefficients, $282$ are nonzero. This is \cref{M-eq:leading}. The same computation gives the long-wavelength form of \cref{M-eq:Xredef}. It also verifies \cref{M-eq:kappaprime} coefficient by coefficient, identically in $\kappa$ and in $t$.

\subsection{Effective metric of the family \texorpdfstring{$S_{\mathrm R}+tS_X$}{S\_R+tS\_X}}\label{si:effmetric}
\modb{In this subsection we derive \cref{M-eq:kappaprime}. It gives the metric on which gravitational waves propagate for the action $S_{\mathrm R}+tS_X$. } For a real coefficient $t$, \cref{M-eq:Xredef} gives \modb{
\begin{equation}\label{eq:stxs}
S^{(2)}_{\mathrm R}+tS^{(2)}_X=[1+(1-f)t]\,\bigl(S^{(2)}_{\mathrm R}+y\,\partial_\kappa S^{(2)}_{\mathrm R}\bigr),\qquad y=(2\kappa-1)ft/[1+(1-f)t] .
\end{equation}} The identity \cref{M-eq:Xredef} was obtained for the Bloch Hessians. Their long-wavelength form then follows from \eqref{M-eq:leading} alone. \modb{The Fierz--Pauli form of the metrics $g_\kappa$}\modb{ \cite{FierzPauli1939}} has the structure \modb{
\begin{equation}\label{eq:fpstructure}
(4\kappa-1)\FP_{g_\kappa}=F_0+\kappa F_1,
\end{equation}}
where $F_0$ and $F_1$ do not depend on $\kappa$. Up to the same factor, the inverse of the background metric is affine in $\kappa$,
\begin{equation}\label{eq:ginv}
(4\kappa-1)\,g_\kappa^{-1}=(4\kappa-1)I-\kappa\,\one\one^{\top}.
\end{equation}
\Cref{eq:fpstructure} was verified symbolically for general strains and covectors (\cref{app:code}). Up to the factor $-\tfrac14$, the long-wavelength Regge form is \modb{
\begin{equation}\label{eq:Phikappa}
\Phi_\kappa\equiv\sqrt{4\kappa-1}\,\FP_{g_\kappa}=(F_0+\kappa F_1)/\sqrt{4\kappa-1},
\end{equation}
which therefore satisfies
\begin{equation}\label{eq:Phishift}
\Phi_\kappa+y\,\partial_\kappa\Phi_\kappa=r\,\Phi_{\kappa'},\qquad
\kappa'=\kappa+y/(1-2y/(4\kappa-1)),\qquad
r=(1-2y/(4\kappa-1))\sqrt{(4\kappa'-1)/(4\kappa-1)} .
\end{equation}} The factor $r$ is positive for $y<\tfrac12(4\kappa-1)$. This gives \cref{M-eq:kappaprime}.

\subsection{Selection at second order}\label{si:hingeproof}
\modb{In this subsection we prove the numbers of free parameters given in \cref{M-tab:jets}. }For every $\kappa>\tfrac12$, the system (O0)--(O2) of \cref{M-eq:conditions} has \modb{the single solution of Regge's weight, up to its normalization (}\cref{M-sec:hingeresults}). The systems are set up on finitely many displacement fields and strains. Regge's weight satisfies (O0)--(O2) on every flat family\modb{ \cite{Regge1961,Schlafli1858}}. Therefore, \modb{if a finite set of fields admits only Regge's weight, then so does the set of all displacement fields and constant strains}. We solve the systems in exact arithmetic at $\kappa=0$ and at four rational values $\kappa>\tfrac12$. We also solve them for all $\kappa>\tfrac12$ at once, with $\kappa$ kept as a symbol (\cref{app:code}). \modb{Every coefficient of the system is $\tfrac12\sqrt{4\kappa-1}$ times a rational function of $\kappa$} \modb{whose denominator does not vanish for $\kappa>\tfrac12$.} \modb{We denote by $\mathbb Q(\kappa)$ the field of the rational functions of $\kappa$ with rational coefficients.} Over this field the system has rank eleven\modb{. A null vector of a system is a vector that the system maps to zero. The null vector of this system is Regge's weight}. The minor of $N(\kappa)$ formed by the rows $14$, $24$, $27$, $36$, $83$, $112$, $147$, $165$, $167$, $177$, $179$ (numbered from $0$ in the order of the archive) and all columns except the value of class A equals
\begin{equation}\label{eq:certificatefull}
-\frac{(5200\kappa^3+2110\kappa^2-1373\kappa+129)\,P_8(\kappa)}{209952\,(4\kappa-1)^{11}},
\end{equation}
where $P_8$ is a polynomial of degree eight. It is given in the archive. We write the numerator in powers of $u=\kappa-\tfrac12$. It has twelve coefficients, and all of them are negative. Therefore, the numerator has no zero for $\kappa\ge\tfrac12$, and the rank is eleven at every $\kappa>\tfrac12$. The numerators of six further minors have greatest common divisor $1$. This confirms the rank independently.

Through second order the displacement of the single vertex suffices. Its rows of order zero are $90$--$119$, and its rows of order two are $150$--$179$. Together these rows have rank eleven over $\mathbb Q(\kappa)$. Their minor formed by the rows $92$, $105$, $151$, $153$, $156$, $159$, $161$, $164$, $171$, $172$, $173$ and all columns except the value of class A equals $20825\,P(\kappa)/[944784\,(4\kappa-1)^7]$, where
\begin{equation}\label{eq:certificate}
\begin{aligned}
8P\bigl(\tfrac12+u\bigr)={}&103968715874798483200\,u^7+190278186128300451328\,u^6\\
&+148082728186366770640\,u^5+63078338923909884304\,u^4\\
&+15774858080363425704\,u^3+2298377315404450304\,u^2\\
&+178777849314236053\,u+5631215004361811 .
\end{aligned}
\end{equation}
Every coefficient is positive. Therefore, the minor has no zero for $\kappa\ge\tfrac12$. Regge's weight is a null vector of these rows for every $\kappa$. Hence, up to normalization, it is their only solution at every $\kappa>\tfrac12$. In exact arithmetic the same rows have rank eleven at $\kappa=0$, $\tfrac35$, $\tfrac34$, $1$ and $2$. Regge's weight satisfies (O1) for every field. As a result, (O0) and (O2) along vertex displacements imply (O1). \Cref{tab:subsystems} lists the ranks of the subsystems.

\begin{table}[h]
\caption{Rank over $\mathbb Q(\kappa)$ of subsystems of the system $N(\kappa)$ of conditions \eqref{M-eq:conditions}, and the number of free jet values. The subsystems are set up on two constant strains and on the displacement of one vertex. Rank $11$ leaves only Regge's weight. The ranks are the same in exact arithmetic at $\kappa=0$, $\tfrac35$, $\tfrac34$, $1$ and $2$}\label{tab:subsystems}
\centering\small
\begin{tabular}{@{}lcc@{}}
\toprule
conditions and fields & rank & free values\\
\midrule
(O0) & 2 & 10\\
(O0), (O1), strains and displacement & 5 & 7\\
(O0), (O1), displacement & 5 & 7\\
(O0), (O1), (O2), strains & 9 & 3\\
(O0), (O2), strains & 9 & 3\\
(O0), (O1) of both families, (O2) of the strains & 9 & 3\\
(O0), (O2), displacement & 11 & 1\\
(O0), (O1), (O2), displacement & 11 & 1\\
(O0), (O2), strains and displacement & 11 & 1\\
(O0), (O1), (O2), strains and displacement & 11 & 1\\
\botrule
\end{tabular}
\end{table} In the same way, the intermediate systems (O0) and (O0), (O1) have \modb{the solution spaces of \cref{M-tab:jets} at every $\kappa>\tfrac12$.} For these intermediate systems a finite set of fields gives only an upper bound on the solution space. This bound is attained. Condition (O0) involves no field. \modb{The jet values $p_{2c}$ do not appear in (O0) and (O1)}, because $\mathcal E$ and its first derivative along a flat family contain only $\varphi(a_c)$ and $\varphi'(a_c)$. The quadratic action of the combination $p_0=2\bar\one$, $p_1=\bar\one$ vanishes. This combination and Regge's weight satisfy (O1) for all fields. \modb{It follows from \cref{M-eq:Xredef} that $X$ satisfies (O1) for all fields.} The strain fields $d^\top hd$ do not depend on $\kappa$. The Regge second variation annihilates these strain fields and the displacement fields \modb{
\begin{equation}\label{eq:ukappa}
u_\kappa=2d^\top g_\kappa\Delta\xi
\end{equation}
on every background. The derivative
\begin{equation}\label{eq:dukappa}
\partial_\kappa u_\kappa=-2(\one^\top d)(\one^\top\Delta\xi)
\end{equation}
is the displacement field of
\begin{equation}\label{eq:xishift}
\xi'=(\one^\top\xi)\,\one/(4\kappa-1),
\end{equation}
since
\begin{equation}\label{eq:gone}
d^\top g_\kappa\one=(1-4\kappa)\,\one^\top d .
\end{equation}
Differentiating $S^{(2)}_{\mathrm R}[u_\kappa,\cdot\,]=0$ with respect to $\kappa$ therefore gives
\begin{equation}\label{eq:dkappaSR}
\partial_\kappa S^{(2)}_{\mathrm R}[u_\kappa,\cdot\,]=0,
\end{equation}}\ignorespaces and the same holds for the strain fields. Thus, the seven-dimensional solution space of \cref{M-tab:jets} satisfies (O0) and (O1) for every displacement field and every constant strain. This includes the fields beyond those of the finite system.

\subsection{Fixed weights}\label{si:fixed}
In this subsection we prove a statement of \cref{M-sec:hingeresults}. A twice differentiable weight $\varphi$ on $(0,\infty)$ satisfies the flatness principle on the Kuhn lattice if and only if $\varphi(A)=\alpha A$. By \cref{M-eq:reggegradient}, Regge's weight satisfies the principle. Conversely, for $\kappa'>\tfrac12$ the background $g_{\kappa'}$ is the strained lattice \eqref{M-eq:strained} of $g_\kappa$ with $h=-(\kappa'-\kappa)\one\one^\top$ at $\eps=1$. It is a flat configuration. The displaced and strained lattices of $g_{\kappa'}$ are flat configurations as well. Therefore, the flatness principle implies (O0)--(O2) at every $\kappa'>\tfrac12$ for the same function $\varphi$. Consider a weight that is the same function at every background and satisfies (O0)--(O2) at each of them. It remains to show that this weight is a multiple of the area. By \cref{M-sec:setting} the flat squared areas for $\kappa>\tfrac12$ are $\tfrac14(2\kappa-1)$, $\tfrac12(3\kappa-1)$, $\tfrac34(4\kappa-1)$ and $4\kappa-1$. The class A area is the positive square root $\tfrac12\sqrt{2\kappa-1}$ of the class A squared area. It is continuous and strictly increasing for $\kappa>\tfrac12$, because its square $\tfrac14(2\kappa-1)$ is. It approaches $0$ as $\kappa$ approaches $\tfrac12$ and grows without bound as $\kappa$ grows. Therefore, it takes every positive value (\cref{M-fig:classarea}). Let $\varphi$ be twice differentiable on $(0,\infty)$ and the same function at every such background. At each $\kappa$ the solution of (O0)--(O2) is $p_{0c}=p_{1c}=\alpha(\kappa)$ and $p_{2c}=0$. Hence, the jet \eqref{M-eq:jets} gives $\varphi''(a_c)=0$ and $\varphi'(a_c)=\varphi(a_c)/a_c=\alpha(\kappa)$ at the four flat areas. Every positive area occurs as the class A area of one background. As a result, $\varphi''(A)=0$ for every $A>0$. The mean value theorem applied to $\varphi'$ yields a constant slope $\alpha_*$. Applied to $\varphi$, it yields $\varphi(A)=\alpha_*A+\beta$. The jet at the class A area reads $\varphi'(a_{\mathrm A})=\alpha(\kappa)$ and $\varphi(a_{\mathrm A})=\alpha(\kappa)\,a_{\mathrm A}$. From these two relations, $\alpha(\kappa)=\alpha_*$ and $\beta=0$. Hence $\varphi(A)=\alpha_*A$ for every $A>0$. Next, we consider four functions $\varphi_c$, one for each class. The argument for class A gives $\varphi_{\mathrm A}(A)=\alpha_*A$ and $\alpha(\kappa)=\alpha_*$. The condition $p_{0c}=\alpha(\kappa)$ then gives $\varphi_c(a_c)=\alpha_*a_c$ for every flat area $a_c$ of class $c$. For the classes B, C and D these flat areas fill the intervals $(\tfrac12,\infty)$, $(\tfrac12\sqrt3,\infty)$ and $(1,\infty)$. We denote $\psi(A)=\varphi(A)/A$. Stationarity alone places $\bigl(\psi(a_{\mathrm A}),\psi(a_{\mathrm B}),\psi(a_{\mathrm C}),\psi(a_{\mathrm D})\bigr)$ in the span of $\bar\one$ and $w(\kappa)$. That span is the solution space of (O0) for every $\kappa>\tfrac12$. Both vectors are null vectors identically in $\kappa$. The $2\times2$ minor of the (O0) system formed by the rows of the steps $(0,0,0,1)$ and $(0,0,1,1)$ and the columns A and C equals $-18(2\kappa-1)$. We computed it with $\kappa$ kept as a symbol (\cref{app:code}). This minor does not vanish for $\kappa>\tfrac12$.

\subsection{Actions nonlinear in the deficit angles}\label{si:deficit}
In this subsection we prove the statements of \cref{M-sec:hingeresults} on actions $S=\sum_\tau F_\tau(\ell,\delta_\tau)$ with $F_\tau(\ell,0)=0$. Since $F_\tau(\ell,0)=0$ for every $\ell$, all derivatives of $F_\tau$ with respect to $\ell$ alone vanish at $\delta_\tau=0$. Therefore, the gradient on a flat configuration is \cref{M-eq:Fgradient}. To second order about a flat configuration we obtain
\begin{equation}\label{eq:F2}
S^{(2)}=\sum_\tau\Bigl[\varphi_\tau\,\delta^{(2)}_\tau+\bigl(\partial_\ell\varphi_\tau\cdot\ell^{(1)}\bigr)\,\delta^{(1)}_\tau\Bigr]+\frac12\sum_\tau\partial_\delta^2F_\tau\,\bigl(\delta^{(1)}_\tau\bigr)^2 ,
\end{equation}
where the first sum is the second variation of $\sum_\tau\varphi_\tau(\ell)\,\delta_\tau$. For $\varphi_\tau=\alpha A_\tau$ this sum is $\alpha S^{(2)}_{\mathrm R}$. The linearized deficit angles $\delta^{(1)}_\tau$ vanish on every displacement mode and every constant strain. These modes are tangent to families of flat configurations. We consider the edge field $V(h)\,e^{ik\cdot x}$. Here $x$ is the midpoint of the edge. The term of order $k^0$ of this field is the constant strain $V(h)$. The term of order $k^1$ is $i(k\cdot x)\,d^\top hd$. It is the edge field $2d^\top g_\kappa\Delta\xi$ of the displacement with
\begin{equation}\label{eq:xiquad}
(g_\kappa\xi)_\nu=\tfrac i2\,(k\cdot x)\,(hx)_\nu-\tfrac i4\,k_\nu\,x^\top hx ,
\end{equation}
since $\partial_\mu(g_\kappa\xi)_\nu+\partial_\nu(g_\kappa\xi)_\mu=i(k\cdot x)h_{\mu\nu}$. In addition, for $\xi$ quadratic in $x$, the difference $\xi(x+d)-\xi(x)$ equals $(d\cdot\partial)\xi$ at the midpoint exactly. Hence $\delta^{(1)}_\tau=O(k^2)$ on these fields. As a result, the last sum of \eqref{eq:F2} adds $O(k^4)$ to $V^\dagger KV$ and $O(k^2)$ to $V^\dagger KW$ (\cref{si:leadingexact}). For small $\partial_\delta^2F_\tau$ the block $W^\dagger K_0W$ remains invertible, because \cref{eq:detW} is nonzero for $\kappa>\tfrac12$. Therefore, the elimination of $W$ changes $Q_2$ only at order $k^4$, and $Q_2$ is that of the linear term.

\section{Computational methods}\label{app:code}

In this section we describe how the statements of the article and of this supplementary information were computed and checked. The code is provided as Online Resource~1 (\texttt{ESM\_1.zip}). Its README lists each script, the statement that it checks and its output.\modb{ The README also states the versions of Python and of its libraries with which all outputs were produced. The file \texttt{SHA256SUMS.txt} gives the SHA-256 checksum of every file of the archive.}

\subsection[Status of the results]{\modb{Status of the results}} \modb{ The results listed in this paragraph are exact. For every $\kappa>\tfrac12$, with $\kappa$ kept as a symbol, we establish the solution spaces of \cref{M-tab:jets} and \cref{tab:subsystems} with the direction $w$ of \eqref{M-eq:w}. In the same way we establish the identity \eqref{M-eq:Xredef}, the long-wavelength formula \eqref{M-eq:leading} and the shifted cone \eqref{M-eq:kappaprime} (\cref{si:leadingexact}). The minors \eqref{eq:certificatefull} and \eqref{eq:certificate} are also established in this way. In addition, the complete system (O0)--(O2) is solved in exact arithmetic on the infinite lattice at $\kappa=0$, $\tfrac35$, $\tfrac34$, $1$ and $2$. The fixed weight is proved in \cref{si:fixed}. The actions nonlinear in the deficit angles are treated in \cref{si:deficit}. We reran the complete archive from a clean copy and reproduced every result line of the published outputs. The only differences were elapsed times.}

\subsection[Exact long-wavelength form]{\modb{Exact long-wavelength form}} The script \texttt{q2\_exact.py} forms the Bloch Hessians of Regge's weight and of the weight $X$ as exact trigonometric polynomials. The coefficients $H_{ab\Delta}$ of \eqref{eq:blochH} lie in the field generated by the five radicals over $\mathbb Q(\kappa)$. The script checks (a)--(c) of \cref{si:leadingexact}. It evaluates $Q_2=V^\top K_2V$ as a table of coefficients of $h_{\mu\nu}h_{\rho\sigma}k_\alpha k_\beta$. The Fierz--Pauli form is expanded as a polynomial in $c$, with $g_\kappa^{-1}=I+c\,\one\one^\top$ and $c=\kappa/(1-4\kappa)$. The substitution of $\kappa$ or of $\kappa'(t)$ is made coefficient by coefficient. All differences in \cref{M-eq:leading}, in the long-wavelength form of \cref{M-eq:Xredef} and in \cref{M-eq:kappaprime} reduce to zero.

\subsection[Geometry of a simplex]{\modb{Geometry of a simplex}} On the backgrounds $g_\kappa$ all $24$ simplices of a cell are isometric, because the permutations of the axes map them onto each other and preserve $g_\kappa$. The edge $(i,j)$ of every simplex contains $j-i$ unit steps. Therefore, the areas and dihedral angles are evaluated once, as functions of the ten squared edge lengths of a reference simplex. The areas follow from the Gram matrices of the edge vectors\modb{. These are the matrices of their scalar products}. The dihedral angles follow from the barycentric gradients \cite{Hartle1985}\modb{. These are the gradients of the affine functions that equal one at one corner of a simplex and zero at the others}.

\subsection[Symbolic computation in \texorpdfstring{$\kappa$}{k}]{\modb{Symbolic computation in $\kappa$}} We computed the first derivatives of the areas and dihedral angles in closed form, with $\kappa$ kept as a symbol. Each of them is a rational function of $\kappa$ times a product of the radicals $\sqrt2$, $\sqrt3$, $\sqrt{2\kappa-1}$, $\sqrt{3\kappa-1}$ and $\sqrt{4\kappa-1}$. Therefore, all subsequent algebra was carried out exactly in the field generated by these radicals over the rational functions of $\kappa$.

\subsection[Second derivatives and the identity \texorpdfstring{\eqref{M-eq:Xredef}}{Eq.~(13)}]{\modb{Second derivatives and the identity~\eqref{M-eq:Xredef}}} The second derivatives of the dihedral angles were obtained in closed form from those of the inverse Gram matrix. For each triangle of the reference simplex all angle derivatives are rational functions of $\kappa$ divided by a single square root. Hence every first and second derivative is again a rational function times a monomial in the five radicals. With these derivatives, \modb{the Bloch Hessians of the actions with the weight $X$ and with Regge's weight} were written as exact trigonometric polynomials in $k$. There is one coefficient for each matrix entry and each phase $e^{ik\cdot\Delta}$. We then verified \eqref{M-eq:Xredef} coefficient by coefficient, identically in $\kappa$. The function $f$ in \eqref{M-eq:Xredef} is unique. Any change of $f$ multiplies the combination $(2\kappa-1)\partial_\kappa S^{(2)}_{\mathrm R}-S^{(2)}_{\mathrm R}$, and this combination is nonzero.

\subsection[Hinge weights]{\modb{Hinge weights}} We impose the conditions \eqref{M-eq:conditions} on periodic lattices $(\Z/N)^4$ with $N=3$ and $N=4$. The gradient \eqref{M-eq:gradient} is a sum of simplex contributions. Its first and second derivatives along the flat families are obtained by automatic differentiation\modb{ \cite{GriewankWalther2008}}\modb{. Automatic differentiation is the exact differentiation of a program by the chain rule}. They are computed for random displacement fields and random constant strains at each of $\kappa=0$, $\tfrac35$, $\tfrac34$, $1$ and $2$. The gradient is linear in the jet values. Therefore, each condition gives a linear system. Its null space is obtained by singular-value decomposition\modb{ \cite{HornJohnson2013}}. It coincides with the null space of the exact computation described next.

We also solved the complete system (O0)--(O2) in exact arithmetic on the infinite lattice at the rational values $\kappa=0$, $\tfrac35$, $\tfrac34$, $1$ and $2$. At these values all squared lengths are rational. We expanded the areas, the dihedral angles and their derivatives to second order as exact series, with coefficients in the field generated by the square roots of rationals. The expansions are taken along two constant strains and along the displacement of one vertex\modb{. This displacement changes the edge lengths of the $120$ simplices that contain the vertex}. At each of these backgrounds the resulting system for the twelve jet values has rank eleven. Its null vector is Regge's weight. For general $\kappa>\tfrac12$ we ran the same computation at $106$ values $\kappa=(\varpi^2+1)/4$ with rational $\varpi$. At these values every coefficient of the system is rational. \modb{However, $\sqrt{2\kappa-1}$ and $\sqrt{3\kappa-1}$ are not rational there. The coefficients are nevertheless rational for the following reason.} Every coefficient for the class $c$ is a sum over triangles $\tau$ of class $c$ of the factor $a_\tau/\sqrt{\Delta_\tau}$ times rational functions of $\kappa$, where \modb{
\begin{equation}\label{eq:discriminant}
\Delta_\tau=M_{aa}M_{bb}-M_{ab}^2
\end{equation}
is the discriminant of the dihedral angle at $\tau$\modb{. Here $M$ is the Gram matrix of the barycentric gradients of the flat simplex}. With $\kappa$ symbolic,
\begin{equation}\label{eq:deltatau}
\Delta_\tau=(2\kappa-1)/(4\kappa-1),\ 2(3\kappa-1)/(4\kappa-1),\ 3,\ 4
\end{equation}
for the classes A to D, and
\begin{equation}\label{eq:atasqrt}
a_\tau/\sqrt{\Delta_\tau}=\tfrac12\sqrt{4\kappa-1}=\tfrac12\sqrt{\abs{\det g_\kappa}}
\end{equation}
for all ten triangles of a simplex.} Therefore, the system is $\tfrac12\varpi$ times a matrix $N(\kappa)$ over $\mathbb Q(\kappa)$. We computed $N(\kappa)$ directly with $\kappa$ kept as a symbol. We used the same two strains, the same displacement and the same second-order series. At $\varpi=3$ and $\tfrac75$ it reproduces all $2160$ coefficients of the computation at fixed $\kappa$. The denominators of its entries are products of powers of $2\kappa-1$, $3\kappa-1$ and $4\kappa-1$\modb{. Hence every entry of $N(\kappa)$ is finite for $\kappa>\tfrac12$}. For (O0), for (O0), (O1) and for (O0)--(O2) the solution spaces of \cref{M-tab:jets} have the dimensions $10$, $7$ and $1$. They are spanned by null vectors that annihilate $N(\kappa)$ identically in $\kappa$. The ranks over $\mathbb Q(\kappa)$ are $2$, $5$ and $11$. The greatest common divisors \modb{of the numerators of the computed maximal minors} are $144(3\kappa-1)$, $2$ and $1$. \modb{ None of them vanishes for $\kappa>\tfrac12$. This confirms the rational reconstruction described below.} The single minors \eqref{eq:certificatefull} and \eqref{eq:certificate} and the ranks of \cref{tab:subsystems} are computed from the same matrix. The archive contains $N(\kappa)$ as plain text. Each line holds one row with its twelve entries as factored rational functions of $\kappa$. Thus, any computer algebra system can recompute the minors.\modb{ The null vectors and the $2\times2$ minor of the (O0) system used in \cref{si:fixed} were obtained in the same way, with $\kappa$ symbolic.}

\modb{Independently, each coefficient was reconstructed} as a rational function of $\varpi$ by Thiele interpolation\modb{ \cite{StoerBulirsch2002}}\modb{. Thiele interpolation reconstructs rational functions by continued fractions}. The reconstruction uses $69$ of these values, with at most sixteen nodes. It agrees exactly with all $106$ values. The denominators vanish only at $\varpi=0$, $\pm1$ and $\pm1/\sqrt3$. From these rational functions we computed exactly the rank over the field of rational functions of $\varpi$, the null vector and the maximal minors. The intermediate systems (O0) and (O0), (O1) were treated in the same way. We consider the weight $X$, given by $p_0=w$ and $p_1=-w$ with $w$ from \eqref{M-eq:w}. We checked that it annihilates the displacement fields at three random covectors $k$ for each of nine values of $\kappa$ between $0$ and \modb{$4$. \Cref{si:hingeproof} gives the exact argument.} \Cref{M-eq:Xredef} \modb{was found by expanding the Bloch Hessian of the weight $X$ in that of the Regge action} and its $\kappa$ derivative at eight values of $\kappa$. The affine structure \eqref{eq:fpstructure} used for \eqref{M-eq:kappaprime} was verified symbolically for general strains and covectors. \Cref{M-eq:kappaprime} was confirmed independently by decomposing the long-wavelength symbol of $S^{(2)}_{\mathrm R}+tS^{(2)}_X$ on two Fierz--Pauli forms. We also verified exactly that $p_0=w(\kappa)$ satisfies (O0) for every $\kappa$. For this we used the first derivatives of the deficit angles with $\kappa$ kept as a symbol. They were summed with the weights $w_c\,a_c$ over the 50 translation classes of hinges.
